\documentclass{article} % For LaTeX2e
\usepackage{booktabs}
\usepackage{iclr2026_conference,times}
\usepackage{graphicx}
\usepackage[colorlinks=true, urlcolor=blue]{hyperref} 
\usepackage{floatrow}
\usepackage{multirow} 

\newfloatcommand{capbtabbox}{table}[][\FBwidth]

\usepackage{color}
\usepackage{soul}
\usepackage{amsmath,amsfonts,bm}

\def\eqref#1{equation~\ref{#1}}
\def\1{\bm{1}}

\DeclareMathAlphabet{\mathsfit}{\encodingdefault}{\sfdefault}{m}{sl}
\SetMathAlphabet{\mathsfit}{bold}{\encodingdefault}{\sfdefault}{bx}{n}

\usepackage{hyperref}
\usepackage{url}

\title{Hojo-TTS-Light V2 Technical Report}

\author{HojoAI Team}

\iclrfinalcopy % Uncomment for camera-ready version, but NOT for submission.
\begin{document}

\maketitle
\lhead{Hojo AI}

\begin{abstract}

We present Hojo-TTS-Light V2, a lightweight streaming zero-shot text-to-speech (TTS) model based on the autoregressive diffusion model (ARDM) framework. Unlike conventional TTS systems that rely on discrete speech tokens, Hojo-TTS-Light V2 directly employs frame-level continuous VAE features as the modeling units of the autoregressive backbone, avoiding discrete quantization and retaining rich acoustic information for high-fidelity speech generation. To further enhance the reconstruction of fine-grained acoustic details, a diffusion-based generative head models the continuous speech latents conditioned on the autoregressive representations.
To improve generation stability in this compact autoregressive architecture, we introduce Stop-Aware Reinforcement Learning (RL) as a post-training strategy following supervised fine-tuning. This further improves synthesis quality and mitigates generation instability, particularly in challenging synthesis scenarios. Extensive evaluations on the Seed-TTS benchmarks show that Hojo-TTS-Light V2 achieves a new performance level among models of approximately 100M parameters, attaining 1.19\% CER on Seed-ZH and 1.85\% WER on Seed-EN. It also achieves strong speaker similarity, with performance remaining competitive against substantially larger models without parameter-count constraints.
Furthermore, we apply few-step distillation with classifier-free guidance (CFG) to substantially reduce the diffusion sampling cost, enabling synthesis with as few as 1–4 function evaluations while largely preserving intelligibility and speaker similarity. These results highlight the potential of Hojo-TTS-Light V2 for efficient on-device deployment. On an NVIDIA GeForce RTX 4090 GPU, the distilled model achieves a mean first-audio latency of 11.9 ms and a real-time factor (RTF) of 0.032, while on an Intel Xeon CPU, it achieves 105.1 ms mean first-audio latency and an RTF of 0.71.
% 导言区引入
% 正文中使用

Code: \url{https://github.com/HojoAI/Hojo-TTS-Light-V2} 
%\href{https://github.com/HojoAI/Hojo-TTS-Light-V2} {GitHub}

Model: \url{https://huggingface.co/HojoAI/Hojo-TTS-Light-V2}
\end{abstract}

%% \section{Submission of conference papers to ICLR 2026}
%% 
%% ICLR requires electronic submissions, processed by
%% \url{https://openreview.net/}. See ICLR's website for more instructions.
%% 
%% If your paper is ultimately accepted, the statement {\tt
%%   {\textbackslash}iclrfinalcopy} should be inserted to adjust the
%% format to the camera ready requirements.
%% 
%% The format for the submissions is a variant of the NeurIPS format.
%% Please read carefully the instructions below, and follow them
%% faithfully.

\section{Introduction}
Recent advances in large language models (LLMs) have greatly boosted high-fidelity text-to-speech (TTS) generation with improved naturalness and semantic coherence. Contemporary speech generation frameworks fall mainly into two categories: autoregressive architectures (AR) \citep{rouard2026continuous, jia2025ditar, xie2025fireredtts, wang2025spark,du2025cosyvoice,hu2026qwen3} and non-autoregressive architectures (NAR) \citep{le2023voicebox, chen2025f5, zhu2026omnivoice, xin2026longcat, wang2025maskgct}. NAR frameworks produce speech tokens or acoustic features in parallel, delivering fast inference at the cost of degraded fine-grained temporal modeling and generation stability. In contrast, AR speech synthesis casts speech generation as a sequential token prediction task analogous to conventional language modeling. It excels at capturing long-range temporal dependencies and preserving semantic consistency, making it the dominant choice for high-quality speech generation research and industrial deployment.

AR speech generation can be roughly divided into two branches: AR models based on discrete tokens \citep{hu2026qwen3,wang2023neural,du2025cosyvoice,hu2026qwen3,zhou2026indextts2} and those based on continuous features \citep{rouard2026continuous,jia2025ditar,zhang2026cutetts}. Discrete-token AR models have demonstrated strong stability, as validated by LLM paradigms, and this approach underpins systems such as CosyVoice \citep{du2025cosyvoice} and IndexTTS \citep{zhou2026indextts2}. Meanwhile, continuous-feature AR models have seen slower progress, largely due to their vulnerability to exposure bias and cumulative error. Nevertheless, recent advances in generative models, particularly diffusion models and flow matching, have opened up new opportunities for continuous-feature autoregressive speech synthesis. By leveraging their strong generative capabilities and tolerance to imperfect conditioning signals, these models offer two key advantages. First, they make the generative head more robust to potentially imperfect hidden states produced by the language model. Second, they enable more faithful reconstruction of fine-grained acoustic details. These complementary properties not only improve the robustness and reconstruction quality of speech generation but also provide a promising foundation for advancing continuous-feature autoregressive speech models.

For the autoregressive temporal backbone, the core research challenge lies in identifying a suitable input representation upon which the LLM performs sequential prediction. Existing speech generation paradigms can be taxonomized by the token types fed into the LLM, mainly including semantic tokens, discrete acoustic tokens, and continuous acoustic representations. Semantic tokens prioritize high-level linguistic information yet lack fine-grained acoustic details, which limits the naturalness and timbre diversity of synthesized speech. To address this limitation, mainstream approaches adopt discrete acoustic quantization to extract fine-grained speech tokens. Residual Vector Quantization (RVQ) \citep{zeghidour2021soundstream} and Finite Scalar Quantization (FSQ, LFQ, etc.) \citep{mentzer2024finite, yu2024language} are among the most prevalent solutions \citep{hu2026qwen3, gong2026moss,wang2023neural,zhou2026indextts2}. RVQ achieves high reconstruction fidelity via multi-stage residual quantization but suffers from complicated training pipelines and unstable training for deep-layer tokens. By contrast, FSQ simplifies the quantization procedure and stabilizes training, yet it is constrained by limited codebook capacity and insufficient fine-grained modeling capability.

In conventional autoregressive speech generation pipelines, LLM token prediction and waveform decoding are treated as two isolated stages\citep{du2025cosyvoice,zhou2026indextts2}. Semantic tokens are fed into the LLM to produce outputs for subsequent frames, which are then directly passed to the decoder without further refinement. Such a paradigm fails to fully exploit the contextual information from the LLM and inevitably discards fine-grained acoustic details, leading to subtle quantization artifacts, insufficient timbre richness, and constrained high-fidelity generation performance. Waveform decoding frameworks typically adopt mel-spectrogram reconstruction loss or raw waveform loss for supervision. 
These losses are only computed at the decoder output and cannot propagate backward across discrete tokens, as the discrete sampling process blocks gradients. Therefore, the acoustic reconstruction objective cannot provide direct feedback to regularize the LLM’s token prediction, and the LLM and waveform decoder are optimized in isolation. This prohibits end-to-end joint optimization of the full generation pipeline under a unified acoustic reconstruction target.

Beyond discrete quantization, recent works \citep{xia2026kall,meng2025autoregressive} have explored continuous acoustic representations for LLM-based speech synthesis, eliminating the need for discrete tokenization. These methods introduce carefully designed objectives to supervise the continuous representations generated by the LLM. Despite these advances, autoregressive generation over continuous features remains susceptible to exposure bias and cumulative prediction errors, which can lead to representation drift over time and ultimately limit generation quality.

To address these limitations, we explore the integration of diffusion-based generative modeling into continuous-feature autoregressive speech synthesis. Unlike conventional regression-based decoders, diffusion models learn to generate acoustic representations through iterative denoising, potentially providing greater robustness to imperfect conditioning signals and accumulated prediction errors from the autoregressive backbone. This generative capability offers a promising way to mitigate exposure bias and cumulative drift during autoregressive generation. Moreover, operating entirely in the continuous feature space allows the reconstruction objective to provide direct gradient feedback to the autoregressive backbone, enabling end-to-end joint optimization of the backbone and generative head. The potential of this paradigm is also reflected in recent work, including CuteTTS \citep{zhang2026cutetts}, dots.tts \citep{lian2026dots}, and PocketTTS \citep{rouard2026continuous}, which demonstrate promising results in continuous-feature autoregressive speech generation.

Building on this paradigm, we propose Hojo TTS, a lightweight continuous-feature autoregressive speech synthesis framework that integrates an autoregressive LLM with a diffusion-based generative head. By combining autoregressive modeling with generative decoding, our framework aims to improve robustness to cumulative prediction errors while enabling end-to-end joint optimization over continuous acoustic representations. In particular, our lightweight model achieves state-of-the-art performance in both speaker similarity and word error rate (WER) among TTS systems with approximately 100M parameters, while remaining competitive with TTS systems across a wide range of model scales. We present the architecture, training methodology, and experimental results of Hojo TTS in the following sections.

Our main contributions are summarized as follows:
\begin{itemize}
\item We introduce Hojo-TTS-Light V2, a streaming TTS model with an 80M-parameter backbone. It combines autoregressive modeling of continuous speech latents with a diffusion-based generative head operating at 12.5 Hz.
Despite its compact size, Hojo-TTS-Light V2 achieves the best overall balance of intelligibility and speaker similarity among models with approximately 100M parameters, delivering strong results across two benchmarks in both intelligibility and speaker similarity. 
Notably, it remains competitive with substantially larger models.

\item We integrate stop-aware reinforcement learning (RL) into post-training to reduce trailing insertion errors. Experimental results show consistent quality improvements over the supervised learning stage, highlighting the effectiveness of RL in improving the robustness of lightweight TTS systems.

\item We develop a few-step distillation approach that reduces the number of function evaluations (NFE) from 10 to 1--4 while largely preserving the quality of synthesized speech.
This improves inference efficiency and demonstrates the potential of Hojo-TTS-Light V2 for low-resource, low-latency deployment, specifically in on-device speech synthesis applications.
\end{itemize}

\begin{figure}
    \centering
    \includegraphics[width=1.0\linewidth]{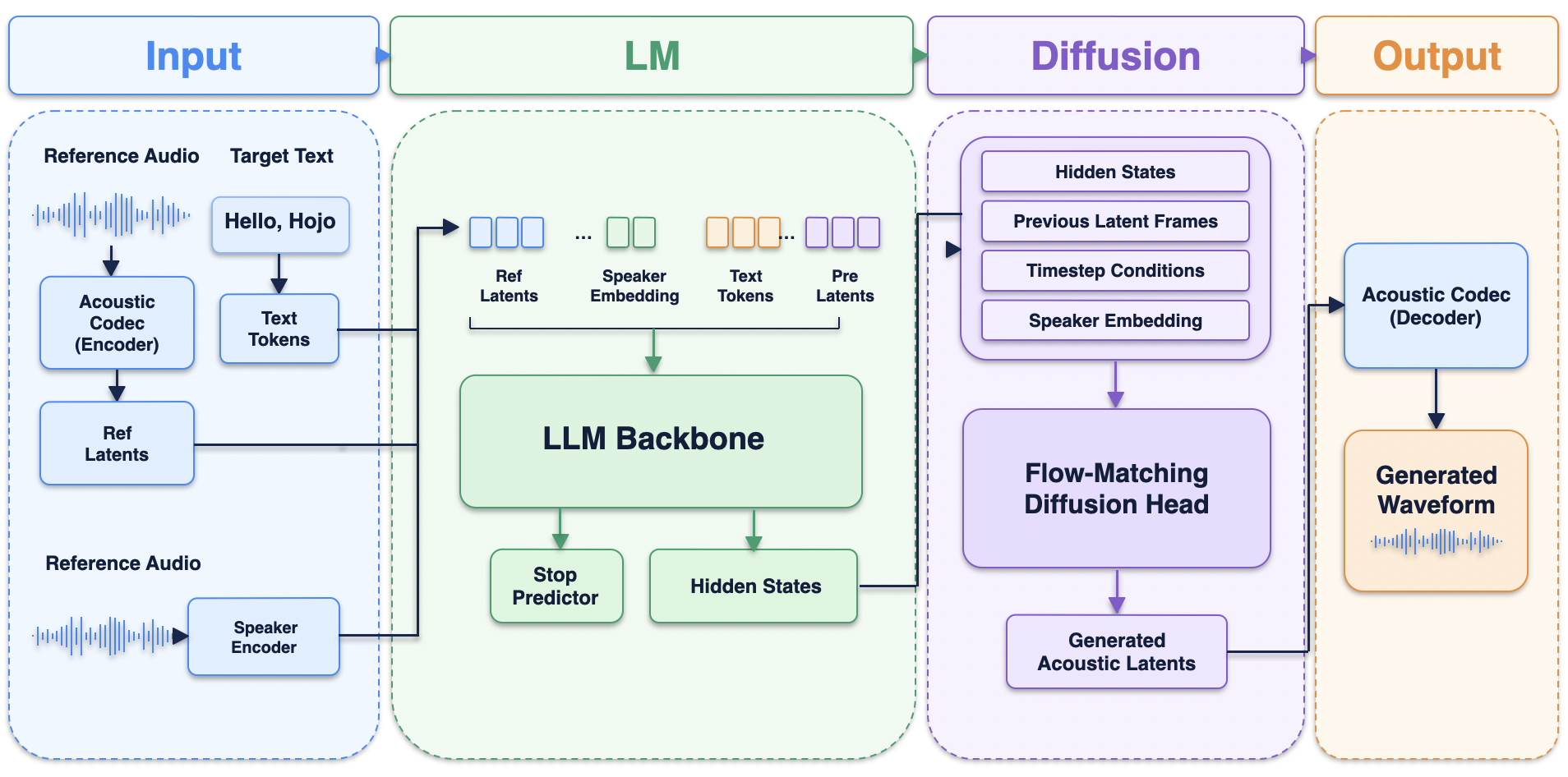}
    \caption{The overview of Hojo-TTS-Light V2}
    \label{fig:placeholder}
\end{figure}

% \begin{figure}
%     \centering
%     \includegraphics[width=0.8\linewidth]{image005.png}
%     \caption{The overview of Hojo-TTS-Light V2}
%     \label{fig:placeholder}
% \end{figure}

% \section{Method}
% \begin{figure}
%     \centering
%     \includegraphics[width=0.8\linewidth]{HojoTTS.pdf}
%     \caption{The overview of Hojo-TTS-Light V2}
%     \label{fig:screenshot004}
% \end{figure}
% \iffalse
% \begin{figure}[h] 
%     \centering 
%     \includegraphics[width=0.8\textwidth]{model.png}
%     \caption{Diagram of the entire model scheme; LLM runs on a relatively small-scale codebook prediction task; After the pre training of the model is completed, a diffusion head module is added to achieve large-scale codebook sampling training through the final hidden layer of LLM.}
%     \label{fig:hierachical binary token block}
% \end{figure}
% \fi

\section{Methods}

\subsection{overview}
\label{headings}
We introduce an voice cloning TTS framework composed of three functional modules: a frozen
acoustic codec, an autoregressive LLM backbone, and a flow-matching diffusion head.

Given a reference audio clip and input text, the model first processes them through three parallel encoding pathways. The frozen acoustic codec encodes the reference audio into continuous acoustic latent representations, while a frozen speaker encoder extracts a speaker embedding that captures the reference speaker's voice identity. Meanwhile, a text tokenizer converts the input text into discrete text tokens. These representations, together with system instructions, are organized into a unified prompt that is fed into the autoregressive LLM. Cross-modal projection layers map the different modalities into the shared embedding space of the LLM, enabling it to model contextual dependencies across text semantics, speaker identity, and reference acoustic information. The LLM then produces frame-level conditional hidden states, which serve as conditioning features for subsequent acoustic generation. A lightweight stop predictor built upon the LLM outputs determines when to terminate the generation process.

Conditioned on the LLM hidden states, previous latent frames, timestep information, and speaker embedding, the flow-matching diffusion head learns to predict the velocity field for target acoustic latent generation. The generated latent sequence is subsequently decoded into the final waveform by the frozen acoustic codec decoder. The acoustic codec and speaker encoder are fixed throughout training. The whole framework is jointly optimized with flow-matching regression loss and cross-entropy loss for stop prediction.

\subsection{Architecture}

\subsubsection{Acoustic Codec}

The acoustic codec adopted in our framework is a convolutional variational autoencoder (Audio-
VAE), which serves as a fixed differentiable audio representation encoder and decoder throughout
training and inference. Its encoder transforms raw input waveforms into compact continuous acous-
tic latent representations, while the decoder reconstructs audio waveforms from predicted latents.
During encoding, the encoder takes 24 kHz waveform as input and outputs posterior mean µas the
continuous latent feature, without sampling from the latent distribution via reparameterization. This
design avoids randomness introduced by latent sampling and delivers stable acoustic representations
for the subsequent autoregressive modeling. The codec operates at a fixed temporal resolution, pro-
ducing one latent frame for each time step of speech. The decoder recovers time-domain waveforms
conditioned on continuous latent sequences generated by the diffusion head.
All parameters of the codec encoder and decoder are frozen in the TTS training pipeline. The codec
only provides a fixed acoustic representation space and waveform reconstruction interface, and it
does not receive gradient updates.

\subsubsection{Speaker Encoder}
The speaker encoder is a pre-trained, fixed feature extractor that produces a low-dimensional speaker
embedding to characterize the unique voice identity of the reference speaker. It takes a short reference audio clip as input and normalizes the speaker information into a fixed-length vector, which is
invariant to text content and prosody within the reference audio.
The extracted speaker embedding is projected into the shared embedding space of the LLM backbone and injected into the unified causal sequence as a dedicated speaker token. It provides persistent
voice identity conditioning for both the autoregressive LLM and the downstream diffusion head. In
the diffusion head, this embedding is further used for Adaptive Layer Normalization Zero (AdaLN-
Zero) \citep{perez2018film}, guiding the diffusion model to synthesize speech consistent with the target
timbre.
The speaker encoder remains frozen during training. It only extracts identity information and does
not participate in parameter optimization.

\subsubsection{Language model}
A causal language model (LM) backbone is employed as the sequence modeling of our TTS framework. 
Following the design of explicit speaker conditioning~\citep{zhang2026cutetts}, 
It accepts a unified causal sequence assembled from multiple modalities, including text tokens, speaker embedding token, and continuous latent acoustic tokens of the reference audio, and learns the cross-modal dependencies among linguistic content, speaker identity, and reference acoustic context.

Before being fed into the LLM, heterogeneous inputs are aligned into a shared embedding space via dedicated cross-modal projection layers. The LLM performs causal self-attention over the composite sequence, and outputs frame-wise hidden states corresponding to each acoustic latent position. These hidden states carry integrated semantic, acoustic, and speaker information, which acts as the primary conditioning signal for the subsequent flow-matching diffusion head.

Attached to the output hidden states of the LLM is a lightweight stop predictor. This binary classifier predicts whether the current acoustic frame marks the end of the target speech segment. During inference, the prediction signal controls the termination of autoregressive generation.

The LLM is initialized from pre-trained weights and updated jointly with the diffusion head and cross-modal projection layers in our end-to-end training pipeline operating in the latent space. It does not handle raw acoustic reconstruction directly; the codec performs waveform encoding and decoding, and the LLM serves to organize multi-modal context and provide conditional representations for audio latent generation.

\subsubsection{Diffusion Head}
The flow-matching diffusion head is responsible for generating continuous acoustic latents conditioned on contextual representations delivered by the LLM backbone. It takes four conditioning signals as input: the hidden state from the LLM backbone, the previously generated acoustic latent frame, the timestep, and the speaker embedding.

Built upon the Diffusion Transformer (DiT) \citep{peebles2023scalablediffusionmodelstransformers} architecture, this module learns to predict the velocity field of the flow-matching Ordinary Differential Equation (ODE), which transforms Gaussian noise to the target acoustic latent. The speaker embedding is injected into each transformer layer via AdaLN-Zero \citep{perez2018film} modulation, enabling fine-grained timbre control consistent with the target speaker identity. %%The design adopts a patch size of 1, ensuring one latent frame is predicted for each corresponding LLM context frame and preserving the native temporal resolution of the acoustic codec.

During training, this head is optimized by flow-matching regression loss, which minimizes the error between the predicted velocity field and the target velocity derived from the linear interpolation path between noise and ground-truth latent. At inference time, numerical integration on the learned velocity field generates acoustic latents step by step, which are then sent to the frozen codec decoder to reconstruct the final speech waveform. The diffusion head is trained end-to-end with the LLM backbone and cross-modal projection layers.

% \iffalse
% Second level headings are in small caps,
% flush left and in point size 10. One line space before the second level
% heading and 1/2~line space after the second level heading.
% \subsubsection{The binary diffusion head}
% \subsubsection{CFG and SOAR}
% \fi

% \subsection{Training}
\label{training}
% \subsection{Training Stage}

%% Citations within the text should be based on the \texttt{natbib} package
%% and include the authors' last names and year (with the ``et~al.'' construct
%% for more than two authors). When the authors or the publication are
%% included in the sentence, the citation should not be in parenthesis using \verb|\citet{}| (as
%% in ``See \citet{Hinton06} for more information.''). Otherwise, the citation
%% should be in parenthesis using \verb|\citep{}| (as in ``Deep learning shows promise to make progress
%% towards AI~\citep{Bengio+chapter2007}.'').
%% 
%% The corresponding references are to be listed in alphabetical order of
%% authors, in the \textsc{References} section. As to the format of the
%% references themselves, any style is acceptable as long as it is used
%% consistently.
\subsection{Pre-training}

The acoustic codec adopts a DAC-style architecture \citep{kumar2023highfidelityaudiocompressionimproved}, following CuteTTS \citep{zhang2026cutetts}. Four complementary loss terms are employed during codec pre-training. First, a mel-spectrogram reconstruction loss ensures the fidelity of reconstructed acoustic features. 
Second, HiFi-GAN-based \citep{Langman2025HiFiTTS2AL} adversarial and feature matching losses enhance the perceptual quality of reconstructed waveforms. 
Third, we introduce an additional similarity loss to preserve the acoustic similarity between the reconstructed and original speech, encouraging the codec to retain speaker-specific characteristics and voice identity during reconstruction. 
Finally, a semantic loss, inspired by the X-Codec paradigm \citep{ye2025codec}, supervises the encoder outputs using intermediate features extracted from a pre-trained Whisper model \citep{pmlr-v202-radford23a}. This semantic regularization encourages the learned latent representations to retain essential linguistic information. The overall codec training objective is formulated as follows:
\begin{equation}
\mathcal{L}_{\mathrm{codec}}
=
\lambda_{\mathrm{mel}}\mathcal{L}_{\mathrm{mel}}(x,\hat{x})
+
\lambda_{\mathrm{adv}}\mathcal{L}_{\mathrm{adv}}(\hat{x})
+
\lambda_{\mathrm{feat}}\mathcal{L}_{\mathrm{feat}}(x,\hat{x})
+
\lambda_{\mathrm{sim}}\mathcal{L}_{\mathrm{sim}}
+
\lambda_{\mathrm{sem}}\mathcal{L}_{\mathrm{sem}}.
\end{equation}

We perform joint training of the LLM backbone and the flow-matching diffusion head \citep{lipman2023flowmatchinggenerativemodeling}. Raw audio waveforms are encoded into continuous latent features by the frozen codec encoder. The resulting latents provide contextual input for the autoregressive LLM and serve as ground-truth supervision for the diffusion head. 
% This pre-training stage is performed over the 200K hours speech corpus. The TTS training objective is formulated as below:

\begin{equation}
	\mathcal{L}_{\text{total}}
	= \lambda_{\text{LM}} \mathcal{L}_{\text{stop}}
	+ \lambda_{\text{FM}} \mathcal{L}_{\text{FM}}
\end{equation}

\begin{equation}
	\mathcal{L}_{\text{stop}}
	= \mathbb{E}\big[
	\mathcal{B}\big(\pi_{\theta_{\text{LM}}}(b \mid \boldsymbol{s}, \boldsymbol{t}, \boldsymbol{p}_{<i}), b^*\big)
	\big]
\end{equation}

\begin{equation}
	\mathcal{L}_{\text{FM}}
	= \mathbb{E}\Big[
	\big\|
	v_{\theta_{\text{DiT}},\theta_{\text{LM}}}(x_t, t \mid h_i, \boldsymbol{s}, \boldsymbol{p}_{i-1})
	- v^*
	\big\|_2^2
	\Big]
\end{equation}

where $\mathcal{L}_{\text{stop}}$ is the binary stop-prediction loss conditioned on speaker embedding $\boldsymbol{s}$, text tokens $\boldsymbol{t}$, and preceding acoustic latents $\boldsymbol{p}_{<i}$. $\mathcal{L}_{\text{FM}}$ is the flow-matching objective. The notation $\theta_{\text{DiT}},\theta_{\text{LM}}$ indicates that the velocity prediction depends on both the DiT head parameters and the LLM parameters $\theta_{\text{LM}}$ that generate the conditioning hidden state $h_i$. The LLM parameters $\theta_{\text{LM}}$ are updated by both losses, while the DiT parameters receive gradients only from $\mathcal{L}_{\text{FM}}$.

\subsection{Supervised fine-tuning (SFT)}
% \iffalse
% We further conduct a fine-tuning stage after the aforementioned pre-training. The fine-tuning dataset totals approximately 5K hours, which contains higher-quality speech samples with more balanced distributions across language, age, gender, and other scenario attributes. It comprises in-house data and rigorously filtered public data. The filtering pipeline adopts strict criteria based on word error rate (WER) and speaker similarity scores to exclude low-quality utterances. During fine-tuning, all components of the TTS framework, including the LLM backbone and flow-matching diffusion head, are jointly optimized on this high-quality corpus to refine perceptual quality and voice-cloning robustness.
% \fi
Following pre-training, we perform supervised fine-tuning on approximately 25,000 hours of higher-quality speech drawn from only public datasets. 
The fine-tuning corpus provides more balanced coverage across languages, speaker age groups, genders, and speech contexts. 
We filter the public data using word error rate (WER) and speaker similarity scores to exclude low-quality utterances. During fine-tuning, we jointly optimize the language model backbone and the flow-matching diffusion head using the same loss of pre-training.
% to improve perceptual quality and make voice cloning more robust. 
The acoustic codec and speaker encoder remain frozen.
%%#########################################1128###########################

% \iffalse
% \section{Methods}
% \label{training}
% \subsection{Pre-training}
% We first pre-train the acoustic codec, followed by the training of our TTS model.

% The acoustic codec adopts the Mimi-style architecture, which aligns with the VAE design used in CuteTTS. Three complementary loss functions are employed during codec pre-training. First, a mel-spectrogram reconstruction loss enforces the fidelity of reconstructed acoustic features. Second, a HiFi-GAN based adversarial loss improves the perceptual quality of synthesized waveforms. Third, a semantic loss, originating from the X-Codec paradigm, supervises encoder outputs with intermediate features extracted from a pre-trained Whisper model. This semantic regularization encourages the latent representations learned by the encoder to retain essential linguistic information.

% After the codec is fully pre-trained and frozen, we proceed to train the LLM backbone together with the flow-matching diffusion head. Raw audio waveforms are first encoded into continuous latent features via the fixed VAE encoder. These continuous latents serve as the input context for the autoregressive LLM and also act as the ground-truth supervision signal for the diffusion head. This joint pre-training stage is carried out on the 200 thousand-hour speech corpus.
% \fi

\subsection{Stop-aware GROW reinforcement learning}
Let $\bm x$ denote the target text, $\bm x_{\mathrm{ref}}$ the reference transcript, and $\bm y_{\mathrm{ref}}$ the reference waveform. 
For each prompt pair $\bm c=(\bm x_{\mathrm{ref}}, \bm y_{\mathrm{ref}}, \bm x)$, the fine-tuned model generates $G$ candidate waveforms $\{\bm {\hat y}^{(k)}\}_{k=1}^{G}$. The ASR transcript of candidate $k$ is $\bm{\hat x}^{(k)}=\operatorname{ASR}(\bm {\hat y}^{(k)})$. 
% We use $j$ to index autoregressive audio frames and $t^{(k)}\in[0,1]$ to denote flow-matching time. 
% The variable $z$ denotes an audio latent.
We write $N_x$ for the number of target text units and $N^{(k)}$ for the number of valid target latent frames in candidate $k$ after re-encoding. A text unit is a word in English and a character in Chinese.
Let $\theta=(\theta_a,\theta_b)$ denote the LM-side and DiT parameters, respectively, and $\phi$ denote the Stop head parameters.
The frozen reference model $\theta_{\mathrm{ref}}$ is initialized from the same supervised fine-tuning (SFT) checkpoint as the policy.
\subsubsection{GROW}
To enhance the the speaker similarity to the reference waveform $\bm y_{\mathrm{ref}}$ and the intelligibility of the target text $\bm x$, a intelligibility reward and a similarity reward are evaluated by a speech recognizer $\operatorname{ASR}(\cdot)$ and a speaker encoder $\operatorname{SPK}(\cdot)$:
\begin{align}
R_{\mathrm{wer}}^{(k)}
&=1-\operatorname{WER}\!\left(
  \operatorname{ASR}(\bm{\hat{y}}^{(k)}),\bm x\right),\\
R_{\mathrm{sim}}^{(k)}
&=\cos\!\left(
  \operatorname{SPK}(\hat{\bm y}^{(k)}),
  \operatorname{SPK}(\bm y_{\mathrm{ref}})\right),
\end{align}
where $\operatorname{WER}(\cdot)$ represents word error rate (WER) for English and character error rate (CER) for Chinese for brevity, and $\operatorname{cos}(\cdot)$ denoted cosine similarity between two speaker embeddings. Linear group-relative weights are obtained by fusing the normalized rewards:
% \begin{align}
% z_r^{(k)}
% =\frac{R_r^{(k)}-\mu_r}{\sigma_r+\epsilon},
% \qquad r\in\{\mathrm{wer},\mathrm{sim}\},\\
% \end{align}
\begin{align}
w^{(k)}
=\lambda_{\mathrm{wer}}z_{\mathrm{wer}}^{(k)}+\lambda_{\mathrm{sim}}z_{\mathrm{sim}}^{(k)},
\label{grow_weights}
\end{align}
where $z_{\mathrm{wer}}^{(k)}$ and $z_{\mathrm{sim}}^{(k)}$ are normalization of rewards within the group candidates. $\lambda_{\mathrm{wer}}$ and $\lambda_{\mathrm{sim}}$ are weights for different rewards. Given the concatenation of a reference waveform and a rollout waveform $\bm y_\mathrm{ref}||\bm {\hat y^{(k)}}$ as input, the target latent $\bm \xi_{1}^{(k)}$ of rollout is extracting from the VAE acoustic encoder.
% \begin{align}
% \bm \xi_{t}^{(k)}=(1-t^{(k)})\bm \xi_{0}^{(k)}+t^{(k)}\bm \xi_{1}^{(k)}, \qquad
% \bm v_j^{\star(k)}=\bm \xi_{1,j}^{(k)}-\bm \xi_{0,j}^{(k)},
% \end{align}
where $t^{(k)}\sim\mathcal U[0,1]$ is a sampling time step of flow-matching, and $\bm \xi_{0}^{(k)}\sim\mathcal N(0, \bm I)$ is a sampling noise.
% \begin{equation}
% \mathcal L_{\mathrm{GROW}}(w)
% =\frac{1}{\sum_{k=1}^{G}N^{(k)}}
%   \sum_{k=1}^{G}\sum_{j=1}^{N^{(k)}}
%   \Big[
%   w^{(k)}\big\|\bm v_{\bm \theta,j}^{(k)}-\bm v_j^{\star(k)}\big\|^2
%   +\beta_{\mathrm{W2}}
%    \big\|\bm v_{\bm \theta,j}^{(k)}-\bm v_{\bm \theta_{\mathrm{ref}},j}^{(k)}
%    \big\|^2
%   \Big],
% \label{eq:grow-objective}
% \end{equation}
\begin{equation}
\mathcal L_{\mathrm{GROW}}(w)
=
\mathbb E
\Big[
  w^{(k)}
  \big\|\bm v_{\bm\theta,j}^{(k)}-\bm v_j^{\star(k)}\big\|^2
  +\beta_{\mathrm{W2}}
  \big\|\bm v_{\bm\theta,j}^{(k)}
       -\bm v_{\bm\theta_{\mathrm{ref}},j}^{(k)}\big\|^2
\Big].
\label{eq:grow-objective}
\end{equation}

where ${\|u\|_D^2=\frac{1}{D}\sum_{d=1}^{D}u_d^2}$.

\subsubsection{Stop-aware RL}
Insertion errors at the tail of utterance and delayed termination are observed from the transcripts generated by an ASR model, which the model produces extra words or characters after completing the target text. Delayed termination enables utterance-final insertions by allowing the autoregressive LM-DiT decoder to continue after the target text has been fully spoken. Limited model capacity may contribute to the error by fitting the stop head conditioned on the hidden features of LM. Better interpretebility and speaker similarity are reported as model size increases~\citep{jia2025ditar}. 
To improve the robustness, we introduce Stop-Aware RL, which combines length of transcripts reward, duration of waveforms reward with frame-level supervision of the stop head.

To count the tail insertion errors of the ASR transcript $\hat{x}^{(k)}$ of candidate $k$ with the target text $x$, $p_\mathrm{ins}$ calculate the radio between the length of tail insertion and the length of target text.
A candidate can avoid the tail insertion penalty by stopping early than accurate completion. Thus, $p_\mathrm{miss}$ is introduced to count the radio of deletions errors before the completion of the target text. 
Let $I_{\mathrm{tail}}^{(k)}$ count the insertion errors at the tail of utterance and $D_{\mathrm{tail}}^{(k)}$ count deletions within the final target units, $p_\mathrm{ins}$ and $p_\mathrm{miss}$ are denoted as follows:
% Given the stop and continue logits $a_1$ and $a_0$, we compute $p_{\mathrm{stop}}=\sigma(a_1-a_0)$ and use a fixed stopping threshold of $0.5$. This keeps the decoding rule constant when assessing changes in stop probabilities after training. 
\begin{align}
p_{\mathrm{ins}}^{(k)} &= C^{(k)}\min\!\left(1,\frac{I_{\mathrm{tail}}^{(k)}}{N_x}\right), \qquad p_{\mathrm{miss}}^{(k)}= \frac{D_{\mathrm{tail}}^{(k)}}{\min(K,N_x)},\\
\end{align}
where $N_x$ is the length of target text units and K is the length of a checking window.
The binary label $C^{(k)}$ determines whether the aligned endpoint is a reliable tail insertions, for example, $C^{(k)}$ equals to 1 when the ASR transcript and the target text are almost fully matched, otherwise $C^{(k)}$ equals 0. 
Meanwhile, the duration penalty of waveforms is introduced to measure how long the generated waveform exceed the estimated duration ${t_{\mathrm{end}}}$ and a compromised period $\mathrm{g}$.
\begin{align}
p_{\mathrm{over}}^{(k)} =
V^{(k)}\min\!\left(
1,\frac{[T^{(k)}-t_{\mathrm{end}}^{(k)}-g]}
        {t_{\mathrm{end}}^{(k)}}\right),
\end{align}
where $\mathrm{T^{(k)}}$ is the duration of waveform candidate $\mathrm{k}$. $V^{(k)}$ indicates whether the candidate is reliable generation without tail insertion errors. Over the edit penalties discussed above, the reward of stop-aware RL $R_{\mathrm{end}}^{(k)}$ is represented as $
-\lambda_{\mathrm{ins}}p_{\mathrm{ins}}^{(k)}
-\lambda_{\mathrm{miss}}p_{\mathrm{miss}}^{(k)}
-\lambda_{\mathrm{over}}p_{\mathrm{over}}^{(k)}$. According to Eq.~\ref{grow_weights}, the weights of Stop-Aware GROW combining with GROW weights in a linear form:
\begin{align}
w_{\mathrm{stop}}^{(k)} &= w^{(k)}+\lambda_{\mathrm{end}}z_{\mathrm{end}}^{(k)}
\end{align}
where $z_{\mathrm{end}}^{(k)}$ is the normalization. 

% \subsubsection{Stop loss}
% The stop head \(S_\phi\) maps the LM hidden state \(h_j^{(k)}\) to the probability of continuing or stopping after frame \(j\) of rollout \(k\). The stop loss \(\mathcal{L}_{\mathrm{stop}}\) averages cross-entropy within each available label class, gives those classes equal weight within a rollout, and then averages over rollouts with valid supervision. The joint objective combines the GROW loss weighted by the sentence-ending reward with this frame-level supervision, whose contribution is scaled by \(\lambda_{\mathrm{stop}}\).
% \begin{align}
% p_{j,b}^{(k)}
% &= \operatorname{softmax}\!\left(S_\phi(h_j^{(k)})\right)_b,
% \qquad b\in\{0,1\},\\
% \mathcal L_{\mathrm{stop}}
% &= -\frac{1}{|\mathcal I|}
% \sum_{k\in\mathcal I}\frac{1}{|\mathcal B^{(k)}|}
% \sum_{b\in\mathcal B^{(k)}}\frac{1}{|\mathcal J_b^{(k)}|}
% \sum_{j\in\mathcal J_b^{(k)}}\log p_{j,b}^{(k)}.
% \end{align}

% \begin{equation}
% \boxed{
% \mathcal L_{\mathrm{GROW\text{-}STOP}}
% = \mathcal L_{\mathrm{GROW}}(w_{\mathrm{stop}})
% + \lambda_{\mathrm{stop}}\mathcal L_{\mathrm{stop}} .
% }
% \end{equation}
\subsection{CFG-guided distillation}
We follow the guidance-step distillation formulation~\citep{zhang2026cutetts} to reduce the denoising steps, while keep distribution matching and consistent performance. Let $i$ denote the index of frames and $t$ the time step of flow-matching. The LM hidden features $\bm h_i$ can be expressed as:
\begin{equation}
\bm h_i = \operatorname{LM}\!\left(\bm y, \bm e^{\mathrm{ref}}, \bm s, \bm e_{<i}\right),
\end{equation}
where $\bm e^{\mathrm{ref}}$ and $\bm e_{<i}$ are the reference and previously generated acoustic hidden features, and $\bm s$ is the speaker embedding.
The teacher DiT $D_T$ predicts velocitiy at the same noisy state $\bm x_{i,t}$, time step $t$, and previous latent frame $\bm p_{i-1}$. The unconditional velocity and conditional velocity are defined as follows:
\begin{equation}
\begin{aligned}
\bm v_{T,i}^u(t)&= D_T\!\left(\bm x_{i,t}, t \mid  \bm p_{i-1}\right),\\
\bm v_{T,i}^c(t) &= D_T\!\left(\bm x_{i,t}, t \mid \bm h_i, \bm s, \bm p_{i-1}\right),
\end{aligned}
\end{equation}
where $\bm p_{i-1}$ is the previous latent frame.
With guidance strength of CFG \citep{ho2022classifier} $\omega$, the guided teacher velocity is defined as follows:
\begin{equation}
\bm v_{T,i}^{\mathrm{g}}(t) = \bm v_{T,i}^c(t) + \omega\left(\bm v_{T,i}^c(t)-\bm v_{T,i}^u(t)\right).
\end{equation}
Let $\bm x_{i,t+\Delta t}^{T}$ be the endpoint obtained by integrating this guided velocity from $\bm x_{i,t}$ over $[t,t+\Delta t]$. Given conditions $c_i=(\bm h_i^c,\bm s,\bm p_{i-1})$ and strength $\omega$, the student predicts the
average velocity over that interval:
\begin{equation}
\begin{aligned}
\mathcal L_{\mathrm{GS}}
&= \mathbb E\!\left[
\left\|
\bm v_{S,i}\!\left(\bm x_{i,t},t,\Delta t\mid c_i,\omega\right)
-\frac{\bm x_{i,t+\Delta t}^{T}-\bm x_{i,t}}{\Delta t}
\right\|_2^2
\right].
\end{aligned}
\end{equation}

\section{Experiments}
\subsection{Data}
The overall training of Hojo-TTS consists two separate training pipelines: acoustic tokenizer and TTS. Both training pipelines utilize only public dataset, which indicates only public dataset training can achieve the STOA on light-weight TTS systems.

The acoustic tokenizer is trained on multi-lingual speech datasets comprising approximately total speech duration of 47k hours. The mixed datasets consist LEMAS~\citep{Zhao2026LEMASLA},
HiFiTTS-2~\citep{Langman2025HiFiTTS2AL}, 
% Emilia~\citep{He2024EmiliaAE}, 
% MLS~\citep{pratap2020mls}, 
% AISHELL~\citep{du2018aishell2transformingmandarinasr}, 
% Common Voice~\citep{Ardila2019CommonVA}, 
LibriTTS-R~\citep{koizumi2023libritts} and FLEUR-R~\citep{ma24c_interspeech}.
% , together with in-house speech data. 
These datasets cover a wide range of speakers, languages, recording conditions, and speaking styles, which provide rich acoustic diversity to learn robust and expressive continuous acoustic representations.

A bilingual dataset with approximately 131K hours duration is considered for the TTS training. It comprises Emilia~\citep{He2024EmiliaAE}, MLS~\citep{pratap2020mls}, and LibriTTS-R~\citep{koizumi2023libritts}. 
% The in-house data provides high-quality speech samples with a more balanced data distribution, complementing the public corpora and contributing to robust voice cloning performance. To support voice cloning, the TTS training data is organized into speaker-matched reference-target pairs, where each sample consists of a reference audio clip and a corresponding target speech segment from the same speaker.

\subsection{Model}
\paragraph*{Acoustic tokenizer} 
The acoustic tokenizer is a DAC-style convolutional architecture~\citep{NEURIPS2023_58d0e78c} following the acoustic tokenizer of CuteTTS~\citep{zhang2026cutetts}. 
The encoder maps 24 kHz waveforms to 64-dimensional continuous latent representations at a frame rate of 12.5 Hz. It uses four downsampling blocks with factors of 3, 5, 8 and 16, respectively. 
% The decoder reconstructs waveforms from a latent distribution using symmetric upsampling blocks. The continuous latent representations indicate the mean of the distribution, while its variance is pre-defined \citep{peng2025vibevoice}.
% with upsampling factors of 16, 8, 5 and 3. 
% The VAE operates at a frame rate of 12.5 Hz with a hop size of 1920 and outputs 64-dimensional continuous latent mean $\mu$ features. 
The codec encoder and decoder are frozen during the joint training of the language model and DiT. 
% We only use the posterior mean mu as the acoustic representation without stochastic reparameterization sampling.
% Preamble:
% Preamble: \usepackage{booktabs}
\paragraph*{TTS} The TTS system is a pruned Qwen3-0.6B \citep{qwen3technicalreport} LLM architecture following by a stop head and a diffusion head. 
The configurations of LM and diffusion head implemented with diffusion transformer (DiT) is shown in Table~\ref{tab:model-architecture}.
The LM is initialized from pruning initialization on CuteTTS pre-trained weights, rather than random initialization.
The pre-trained ECAPA-based speaker encoder~\citep{zhang2026cutetts} is adopted to extracts 256-dimensional speaker conditions. 
A 1024-dimensional linear stop head predicts the stop probability to terminate generation conditioned on the LM hidden states.
% Reference audio for speaker embedding extraction is constrained to 2--8 seconds; shorter utterances are repeated for padding, and longer ones are truncated.
% The LM consists 7 transformer layers, a hidden dimension of 1024, and grouped-query attention containing 16 query heads and 8 KV heads. The feed-forward intermediate dimension is set to 3072 and the Rotary Position Embedding (RoPE) with $\theta=10^6$ is adopted. 
% We resize the vocabulary to 16385 tokens and tie the input/output embeddings. 

%%%FlashAttention-2 is the default attentxion implementation, falling back to %%%PyTorch SDPA when FlashAttention is unavailable. The \texttt{vae\_to\_lm} %%%linear layer and layer normalization project 64-dimensional acoustic latents %%%into the 1024-dimensional LLM embedding space. Similarly, a linear projection %%%maps 256-dimensional speaker embeddings into the same shared space. 
\begin{table}[t]
  \centering
  \caption{Model architecture configurations.}
  \label{tab:model-architecture}
  \begin{tabular}{@{}lccc@{}}
    \toprule
      & LM & DiT \\
    \midrule
    Number of layers    & 7      &    4    \\
    Hidden dim          & 1024   &    1024    \\
    Query heads         & 16   &   16     \\
    Key/ Value heads    & 4      &    2    \\
    FFN dim             & 1536   &   4096     \\
    Parameters (M)      & 86.5   &   70.5     \\
    \bottomrule
  \end{tabular}
\end{table}
% \paragraph*{DiT}
% The flow-matching DiT head contains 4 transformer layers with a hidden dimension of 1024 and a Feed-Forward Network (FFN) dimension of 4096. It uses 16 query heads and 2 Key-Value (KV) heads, RoPE $\theta=10000$, and Root Mean Square Layer Normalization (RMSNorm). 
% A latent frame is predicted for each LLM context frame. Speaker identity is injected into every transformer layer via AdaLN-Zero modulation. The DiT accepts four conditioning inputs: contextual hidden states from the LLM, the previous latent frame, scalar time embedding, and speaker embedding. Time embeddings are processed through a two-layer SiLU Multi-Layer Perceptron (MLP).

%The total number of trainable parameters is 197.69M. We adopt mixed-precision %training: the LLM is trained in bf16, while the VAE, speaker encoder and DiT head run %in fp32. 
%%%Training is performed with distributed data parallelism (DDP) across 7 GPUs. 
\paragraph*{Configuration} The AdamW optimizer is used with a learning rate of $5\times10^{-5}$, $\beta_1=0.9$, $\beta_2=0.95$, and weight decay of 0.01. Gradient clipping is applied with a threshold of 1.0, and the learning rate warms up over the first 1\% of training steps. 
%%%The per-device batch size is 14, with gradient accumulation of 5. %%%The maximum sequence length is limited to 2048 tokens.
% For the flow-matching objective, the time $t$ is sampled from a logit-normal distribution. 
HojoTTS use an NFE (Number of Function Evaluations) of 10, which is served as a teacher model for distillation. Fot the experiments of distillation, the student models use NFE of 4, 2 and 1.

\subsection{Evaluation metrics}
Objective metrics include speaker similarity and intelligibility. 
Speaker similarity is the cosine similarity between WavLM-based ECAPA-TDNN\citep{desplanques2020ecapa} embeddings~\citep{chen2022wavlm} of ground-truth and synthesized speech. 
We measure intelligibility using WER for English and CER for Mandarin, with a Paraformer-zh~\citep{gao2022paraformer} for Mandarin Seed-TTS, Whisper-large-v3~\citep{radford2023whisper} for English Seed-TTS and Faster-Whisper-large-v3~\citep{pmlr-v202-radford23a} for LibriSpeech-PC~\citep{meister2023librispeech}.

\subsection{Baselines}
We conduct comprehensive comparisons against a wide range of zero-shot TTS systems, including M5-TTS~\citep{li2026m5}, PocketTTS~\citep{rouard2026continuousaudiolanguagemodels, orsini2026pockettts}, MOSS-TTS-Nano~\citep{gong2026moss}, Audio8-TTS-0.1B~\citep{edge0audio8tts2026},  CuteTTS~\citep{zhang2026cutetts} and Kokoro-TTS~\citep{hexgrad2025kokoro}.

\subsection{Experimental Results}
% \begin{table}[h]
%   \centering
%   \caption{codec evaluation}
%  \resizebox{1.0\textwidth}{!}{
%   \begin{tabular}{l | c| c| c| c| c| c| c| c| c}
%     \toprule
%     \multirow{2}{*}{Model} & \multirow{2}{*}{Size} & \multicolumn{2}{c}{SIM} & \multicolumn{2}{c}{STOI} & \multicolumn{2}{c}{PESQ\_NB} & \multicolumn{2}{c}{PESQ\_WB} \\
%     & & en(librispeech) & zh(aishell2) & en(librispeech) & zh(aishell2) & en(librispeech) & zh(aishell2) & en(librispeech) & zh(aishell2) \\
%     \midrule
%     qwen3-tts-12hz\_rvq\_codec   &    & 0.99          & 0.991        & 0.958       & 0.92          & 3.68       & 3.38       & 3.19            & 2.93 \\ \hline
%     moss\_nano\_audio\_tokenizer &    & 0.9686 & 0.9797 & 0.9451 & 0.9056 & 3.44617 & 3.21948 & 2.839639 & 2.68872 \\ \hline
%     BSQ\_ $2^{14}$    &  42M     & 0.9055 & 0.9593 & 0.8824     & 0.812    & 2.672       & 2.498 & 1.993       & 2 \\ \hline 
%     BSQ\_ $2^{32}$   &  42M    & 0.9623 & 0.9743 & 0.9249 & 0.8802 & 3.19          & 2.965 & 2.5137 & 2.471 \\ \hline
%     BSQ\_ $2^{128}$ &  42M    & 0.9855 & 0.9864 & 0.9562    & 0.9239 & 3.6997 & 3.435 & 3.1906     & 3.036 \\
%     \bottomrule
%   \end{tabular}
%   }
%   \label{tab:audio_codec_metric}
% \end{table}

% \paragraph*{Speech Codec}
\subsubsection{Performance of training stages}
Table~\ref{tab:pretrain_sft_results} summarizes performance among the training stages.
SFT improves the intelligibility on Seed-EN and Seed-ZH and enhances speaker similarity on all three testing sets, while the intelligibility is remained at the same level on LS-PC.
Stop-aware RL further decreases both intelligibility metrics and increases speaker similarity on all testing set.
Overall, the final model outperforms the pretrained baseline across all metrics.
\begin{table*}[ht]
\centering
\caption{Evaluation results on LibriSpeech-PC and Seed-TTS after pretraining, SFT, and Stop-aware RL. A-WER or A-CER denote average word or character error rate, W-WER or W-CER denote weighted word or character error rate and SIM denotes speaker similarity.}
\label{tab:pretrain_sft_results}
\small
\resizebox{\textwidth}{!}{%
\begin{tabular}{lrrrrrrrrr}
\toprule
& \multicolumn{3}{c}{LS-PC}
& \multicolumn{3}{c}{Seed-EN}
& \multicolumn{3}{c}{Seed-ZH} \\
\cmidrule(lr){2-4}\cmidrule(lr){5-7}\cmidrule(lr){8-10}
Model
& A-WER $\downarrow$ & W-WER $\downarrow$ & SIM $\uparrow$
& A-WER $\downarrow$ & W-WER $\downarrow$ & SIM $\uparrow$
& A-CER $\downarrow$ & W-CER $\downarrow$ & SIM $\uparrow$ \\
\midrule
Pre-training
& 2.31 & 2.18 & 0.684
& 4.52 & 3.62 & 0.677
& 1.94 & 1.97 & 0.716 \\
SFT
& 2.32 & 2.22 & 0.689
& 2.25 & 2.24 & 0.684
& 1.65 & 1.68 & 0.736 \\
Stop-aware RL
& 1.99 & 1.91 & 0.724
& 1.85 & 1.86 & 0.711
& 1.19 & 1.23 & 0.754 \\
\bottomrule
\end{tabular}
}
\end{table*}

\subsubsection{Zero-shot TTS comparison}

\begin{table*}[t]
  \centering
  \small
  \caption{Performance comparison of TTS systems on LibriSpeech-PC (LS-PC), Seed-EN, Seed-ZH, and Seed-Hard.
  ``---'' denotes unavailable results; \textbf{bold} and \underline{underlined}
  indicate the best and the second-best results, respectively. 
  $\diamondsuit$ denotes the scores reported in M5-TTS. 
% $\clubsuit$ means the results obtained from the scores reported in CuteTTS. 
$\spadesuit$ means the results are obtained via evaluation of released models.}
  \label{tab:tts-comparison}
  \resizebox{\textwidth}{!}{%
  \begin{tabular}{@{}l c c c c c c c c c c@{}}
    \toprule
    \multirow{2}{*}{Model} &
    \multirow{2}{*}{\shortstack{Main Model\\Parameters (M)}} &
    
    \multirow{2}{*}{Setting} &
    \multicolumn{2}{c}{LS-PC} &
    \multicolumn{2}{c}{Seed-EN} &
    \multicolumn{2}{c}{Seed-ZH} &
    \multicolumn{2}{c}{Seed-Hard} \\
    \cmidrule(lr){4-5} \cmidrule(lr){6-7} \cmidrule(lr){8-9} \cmidrule(lr){10-11}
    & & &
    WER$\downarrow$ & SIM$\uparrow$ &
    WER$\downarrow$ & SIM$\uparrow$ &
    CER$\downarrow$ & SIM$\uparrow$ &
    CER$\downarrow$ & SIM$\uparrow$ \\
    \midrule
    Ground truth & --- & --- & 2.46 & 0.695 & 2.07 & 0.734 & 1.25 & 0.755 & --- & --- \\
    \midrule
    M5-TTS (CPT)$^{\diamondsuit}$   & 50 & Clone & --- & --- & 3.60 & 0.53 & 1.70 & 0.64 & 20.92 & 0.57 \\
    M5-TTS (GRPO)$^{\spadesuit}$ & 50 & Clone & 3.32& 0.501& 2.85 & 0.532 & 1.39 & 0.647 & 18.34& 0.586 \\
    Audio8-TTS Preview$^{\spadesuit}$ & 170 & Clone & \underline{2.02} & 0.538 & 1.89 & 0.567 & \underline{1.21} & 0.68 & \underline{15.27} & 0.631 \\
    MOSS-TTS-Nano$^{\spadesuit}$ & 100 & Clone & 5.04& 0.480& 8.25 & 0.501 & 2.97 & 0.642 & 15.58 & 0.623 \\
    Pocket TTS$^{\diamondsuit}$ & 100 & Clone & ---& ---& \underline{1.86} & 0.47 & --- & --- & --- & --- \\
    %Hojo-TTS-Light     & 80   & Voice Cloning & 2.15          & 0.40          & 3.63          & 0.17          & 21.10 & 0.36 \\
    CuteTTS$^{\spadesuit}$ & 200 & Clone & 2.34 & \textbf{0.787} & 2.36 & \textbf{0.767} & 1.49 & \textbf{0.781} & 17.00 & \textbf{0.741} \\
    \textbf{Hojo-TTS-Light V2} & 80 & Clone & \textbf{1.96}& \underline{0.724}& \textbf{1.85} & \underline{0.711} & \textbf{1.19} & \underline{0.754} & \textbf{14.67} & \underline{0.722} \\
    \midrule
    M5-TTS$^{\spadesuit}$ & 50 & Custom & 2.59& ---& 1.80& --- &  1.24& --- & 14.80& --- \\
    Pocket TTS$^{\diamondsuit}$ & 100 & Custom & --- & --- & 1.90 & --- & --- & --- & --- & --- \\
    Kokoro-TTS$^{\diamondsuit}$ & 82 & Custom & --- & --- & 2.04 & --- & 1.40 & --- & 6.33 & --- \\
    \bottomrule
  \end{tabular}%
  }
\end{table*}
Table~\ref{tab:tts-comparison} shows that Hojo-TTS-Light V2 achieves the lowest WER and CER among the voice-cloning systems on all four evaluation sets: 1.96 WER on LS-PC, 1.85 WER on Seed-EN, 1.19 CER on Seed-ZH, and 14.67 CER on Seed-Hard.
The speaker similarity of Hojo-TTS-Light V2 are the second best only to CuteTTS, despite a smaller parameter count (157M versus 200M).
Hojo-TTS-Light V2 also achieves slightly better intelligibility than Pocket TTS in WER (1.85 versus 1.86) on Seed-EN which Pocket TTS do not supports zero-shot speech cloning of Mandarin.
Against custom-voice systems, it perfoms better or at least the same level of intelligibility on three of four testing sets, but only worse Seed-Hard CER than Kokoro-TTS.

Together, these results indicate that Hojo-TTS-Light V2 realizes good balance of performance between intelligibility and speaker similarity across English and Mandarin zero-shot voice cloning.
\subsubsection{Guidance-step distillation}
Table~\ref{tab:seedtts-guidance-step} compares the teacher model with student models using fewer sampling steps.
The one-step student model achieves an English WER of 1.86\% and a Madrian CER of 1.13\%, compared with 1.85\% and 1.19\% for the teacher model.
However, the performance of speaker similarity gradually degrades as the number of inference steps decreases. Similarity decreases from 0.711 to 0.688 in English and from 0.754 to 0.725 in Chinese.
% The two- and four-step students retain intermediate SIM values, while WER and CER do not change monotonically with the number of steps.
% Requires \usepackage{booktabs}
% Requires \usepackage{booktabs}
\begin{table}[t]
\centering
\caption{Seed-TTS results for the teacher and few-step distilled
models. The teacher uses CFG 1.0, and the student models use CFG guidance 2.0.}
\label{tab:seedtts-guidance-step}
\begin{tabular}{lrrrr}
\toprule
& \multicolumn{2}{c}{Seed-EN} & \multicolumn{2}{c}{Seed-ZH} \\
\cmidrule(lr){2-3}\cmidrule(lr){4-5}
Model & A-WER $\downarrow$ & SIM $\uparrow$
      & A-CER $\downarrow$ & SIM $\uparrow$ \\
\midrule
Teacher (10 steps)  & 1.85 & 0.711 & 1.19 & 0.754 \\
\midrule
Student (4 steps) & 2.07 & 0.701 & 1.23 & 0.738 \\
Student (2 steps) & 2.03 & 0.700 & 1.18 & 0.739 \\
Student (1 step)  & 1.86 & 0.688 & 1.13 & 0.725 \\
\bottomrule
\end{tabular}
\end{table}

\subsubsection{Efficiency Evaluation}

We evaluate the end-to-end inference efficiency of the distilled model on the Seed-TTS eval test set, with the number of function evaluations (NFE) fixed to 1. All experiments are conducted using PyTorch, and performance is benchmarked on two hardware platforms: a single NVIDIA RTX 4090 GPU and an Intel Xeon Platinum 8352V CPU running at 2.10 GHz. For CPU evaluation, we deploy the same streaming pipeline using ONNX Runtime with the CPU execution provider, configured with 4 intra-op threads, 1 inter-op thread, a maximum of 4 OpenMP threads, and 1 OpenBLAS thread.

We assess inference efficiency using two complementary metrics: first-audio latency and real-time factor (RTF). First-audio latency measures the time elapsed from the start of generation to the production of the first audio frame, capturing the responsiveness of streaming synthesis. RTF measures the ratio of total synthesis time to the duration of the generated speech, with values below 1 indicating real-time synthesis capability. All measurements exclude model loading and warm-up overhead.

As reported in Table~\ref{tab:efficiency-evaluation-results}  Hojo-TTS-Light V2 achieves a mean first-audio latency of 11.9 ms and an RTF of 0.032 on the RTX 4090, demonstrating highly efficient GPU inference and outperforming the competing baselines on both metrics. Notably, the model also maintains efficient CPU execution, achieving a mean first-audio latency of 105.1 ms and an RTF of 0.71 on the Intel Xeon CPU. The latter result confirms that the model can sustain real-time streaming synthesis even without a dedicated GPU, highlighting its potential for low-latency interactive applications and resource-constrained deployment.

\begin{table}[t]
  \centering
  \caption{End-to-end efficiency across representative TTS systems,
           measured by first-audio latency and real-time factor (RTF).}
  \label{tab:efficiency-evaluation-results}
  \begin{tabular}{@{}lccccc@{}}
    \toprule
    \multirow{2}{*}{Model}
      & \multirow{2}{*}{\shortstack{Main Model\\Parameters (M)}}
        & \multicolumn{3}{c}{Latency (ms)$\downarrow$}
          & \multirow{2}{*}{RTF$\downarrow$} \\
    \cmidrule(lr){3-5}
    & & Mean & P50 & P95 & \\
    \midrule
    F5-TTS                & 300 & 628.2 & 622.2 & 667.5 & 0.122 \\ 
    \midrule
    CuteTTS       & 200 & 49.0 & 48.7 & 52.3 & 0.184 \\
    CuteTTS-distill & 200 & 37.6 & 37.1 & 40.8 & 0.109 \\
    \midrule  
    MOSS-TTS-Nano          & 100 & 123.8 & 122.7 & 142.8 & 0.778 \\
    ZipVoice              & 100 & 200.5 & 191.3 & 250.0 & \textbf{0.030} \\
    Pocket TTS            & 100 & 51.0  & 50.7  & 52.9  & 0.125 \\
    \midrule

    Hojo-TTS-Light V2-distill  & 80 & \textbf{11.9} &  \textbf{11.8} &  \textbf{12.3} & 0.032\\
    \bottomrule
  \end{tabular}
\end{table}

\section{Conclusion}
In this work, we present Hojo-TTS-Light V2, a voice-cloning text-to-speech (TTS) model built upon the ARDM framework. Our training pipeline consists of two stages: we first train a high-fidelity acoustic codec that maps raw waveforms to continuous latent representations, and then train an end-to-end TTS model on top of the frozen codec. Unlike conventional discrete-token TTS systems, this design avoids quantization artifacts and preserves fine-grained acoustic information by operating directly on continuous latents. A diffusion head conditioned on the LLM hidden states further mitigates cumulative drift—a well-known challenge in autoregressive models that generate continuous speech features. Notably, despite a compact 80M-parameter backbone LM, our model achieves state-of-the-art reconstruction quality among systems with fewer than 100M parameters, with clear gains over existing counterparts of comparable size. Moreover, it remains highly competitive even against substantially larger models that are not subject to such parameter constraints. The model also supports streaming inference, unlocking considerable potential for edge-device deployment. Experimental results demonstrate that our framework generates natural, high-fidelity speech while supporting zero-shot voice cloning.

% Nevertheless, our method still has limitations. The quality of generated speech is bounded by the representation capacity of the pre-trained codec, and the model may struggle with extremely long sentences or highly prosody-shifting utterances. Additionally, the current system focuses on voice cloning and synthesis in Chinese and English. In future work, we plan to improve the latent codec, enhance the modeling of expressive prosody, extend the framework to more languages, support richer voice design controls, and further optimize streaming inference for resource-constrained edge devices.

\section{Limitations}

Nevertheless, our method still has limitations. The quality of generated speech is bounded by the representation capacity of the pre-trained codec, and the model may struggle with extremely long sentences or highly prosody-shifting utterances. In addition, the current system focuses on voice cloning and synthesis in Chinese and English. In future work, we plan to improve the acoustic codec, enhance the modeling of expressive prosody, extend the framework to more languages, support richer voice design controls, and further optimize streaming inference for resource-constrained edge devices.

\section*{Contributors}
\addcontentsline{toc}{section}{Contributors}
\paragraph*{Authors}  Feipeng Wang, Wanli Sun,  Mingjie Jin,  Haihai Ren,  Guohui Cui, Dan Su

\bibliography{iclr2026_conference}
\bibliographystyle{iclr2026_conference}

% \appendix
% \section{Appendix}

\end{document}